\documentclass[11pt]{article}
\usepackage[utf8]{inputenc}
\usepackage{hyperref}
\usepackage{enumitem}
\usepackage{float}
\usepackage{graphicx}
\usepackage{caption}
\usepackage{calc}
\usepackage{mathrsfs}
\usepackage{fancyhdr}
\usepackage{amssymb}
\usepackage{amsmath}
\usepackage{bm}
\usepackage{braket}
\usepackage{abstract}
\usepackage{xcolor}
\usepackage{appendix}
\usepackage{cite}
\newcommand{\scri}{\mathcal{I}^{+}}
\newcommand{\dd}{\mathrm{d}}
\newcommand{\ee}{\mathrm{e}}
\newcommand{\Ecal}{\mathcal{E}}
\newcommand{\Gcal}{\mathcal{G}}
\newcommand{\lPl}{\ell_{\mathrm{Pl}}}

\newcommand{\Mend}{M_{\mathrm{end}}}
\newcommand{\Thaw}{T_{\mathrm{H}}}
\newcommand{\rms}{\mathrm{rms}}
\newcommand{\Var}{\operatorname{Var}}
\newcommand{\Cov}{\operatorname{Cov}}
\newcommand{\threej}[6]{\begin{pmatrix} #1 & #2 & #3 \\ #4 & #5 & #6 \end{pmatrix}}

\title{\normalsize\bf Stochastic Supertranslation Memory of Evaporating Black Holes}
\author{\normalsize {\sc Nihar Ranjan Ghosh\footnote{\tt g.nihar@iitg.ac.in}}\\
\normalsize \em Department of Physics, Indian Institute of Technology Guwahati\\
\normalsize \em Guwahati 781 039, India}
\date{\today}

\begin{document}
\maketitle

\begin{abstract}
We investigate the gravitational displacement memory that Hawking radiation leaves at future null infinity once a Schwarzschild black hole has evaporated completely, with the evaporation described adiabatically by the outgoing Vaidya geometry. Integrating the supermomentum constraint over the whole evaporation expresses the electric memory potential, multipole by multipole, in terms of the angular distribution of the radiated energy. The expectation value of the memory vanishes exactly, also for a moving black hole and for one that carries supertranslation hair implanted before it evaporates. The memory itself, however, does not vanish. Since the Hawking quanta are detected in random directions, the radiated energy carries an angular shot noise, which the constraint converts into a zero-mean, nearly Gaussian random supertranslation of the final vacuum, with angular power spectrum $C_L\propto\lambda_L^{-2}\ln(M_0/M_{\rm end})$, where $\lambda_L=(L-1)L(L+1)(L+2)$. Evaluating the greybody factors numerically for massless fields of spin $0$, $\frac12$, $1$ and $2$, we obtain the sky-averaged mean-square memory $\langle\Delta C^2_{\rm rms}\rangle=\ell_{\rm Pl}^2\int K_{\rm eff}\,\dd\ln M$, with $K=0.804$, $1.048$, $1.333$ and $1.934$ for a real scalar, a Weyl fermion, the photon and the graviton, and $K_{\rm eff}$ their power-weighted average; the quadrupole carries $62.5\%$ in every case. In a step model of the Standard Model content, a solar-mass black hole leaves an rms memory of about $9.8$ Planck lengths. We show that the angular shot noise survives measurements of finite duration, that in a conserving recoil model the momentum of the hole saturates at about $0.3$ Planck momenta while the quadrupole memory changes by about $10^{-3}$, and that typical pure states reproduce the memory variance of the ensemble constrained by the conservation laws. The Planck-scale end point of the evaporation is the main remaining uncertainty.
\end{abstract}

\vspace{2em}
\section{Introduction}\label{sec:intro}

Black holes provide a unique arena in which gravity, thermodynamics and quantum theory meet. The identification of the horizon area with entropy \cite{bekenstein73} and the discovery that black holes radiate thermally \cite{hawking75} show that the horizon carries degrees of freedom whose dynamics is not captured by the classical geometry alone. If the radiation is exactly thermal, the evaporation turns a pure state into a mixed one \cite{hawking76}, and the resulting information loss paradox, together with the Page curve that unitarity demands \cite{page93,almheiri21}, has made the fine structure of the Hawking radiation a question of central importance.

A further layer of structure comes from the asymptotic symmetries of gravity. The Bondi--van der Burg--Metzner--Sachs (BMS) group \cite{bondi62,sachs62} extends the Poincar\'e group of asymptotically flat spacetimes by an infinite set of supertranslations, angle-dependent translations of retarded time at null infinity. Supertranslation invariance, Weinberg's soft graviton theorem and the gravitational memory effect are three faces of the same infrared structure \cite{strominger14,he15,sz16,strominger17}. The memory effect, the permanent relative displacement of test masses after a burst of radiation, was found in linearized gravity \cite{zeldovich74,braginsky87} and in its nonlinear form by Christodoulou \cite{christodoulou91,thorne92,wiseman91}, and it is sourced by any flux of energy that reaches null infinity, whether gravitational, electromagnetic or carried by massless particles \cite{bieri14,tolish14}. In the language of asymptotic symmetries the memory is a transition between two vacua of the gravitational field related by a supertranslation \cite{sz16,compere16a,hollands17}.

These ideas have changed the way black holes are viewed. Black holes can carry supertranslation hair, or soft hair \cite{hps16,hps17}, the horizon itself supports supertranslation-like symmetries \cite{donnay16,ghosh261,ghosh26,maitra20}, and the hard Hawking quanta may be entangled with soft modes in a way that bears on the firewall argument \cite{pv21}. Supertranslated black holes and their Hawking radiation have been studied in detail \cite{compere16b,chu18,compere19,chiang20}: the Unruh and Hawking radiation are invariant under matter-induced supertranslations \cite{compere19}, while a flow-induced supertranslation of a dynamical black hole can modify its Hawking temperature \cite{chiang20}. In our earlier work we showed that an asymptotic structure with Kerr-like electric parity at null infinity can be generated directly from the Schwarzschild solution through two successive BMS supertranslations \cite{ghosh25}, and that horizon-BMS Goldstone modes on an evaporating Vaidya background are dynamically filtered by the shrinking horizon \cite{ghosh26}. A natural question that connects these strands is the following: what memory does the Hawking radiation itself leave at null infinity once the black hole has evaporated completely?

The answer is not obvious. A Schwarzschild black hole at rest radiates isotropically on average, and an isotropic flux leaves no memory. On the other hand, the radiation consists of a large number of quanta, about $4.5\,(M_0/m_{\rm Pl})^2$ for a scalar field, each of which reaches null infinity in one direction. The energy radiated per unit solid angle therefore fluctuates, and through the supermomentum constraint so does the memory. Page \cite{page80} and Flanagan \cite{flanagan21a,flanagan21b} have pointed out that the random recoils of an evaporating hole make its position and its BMS charges fluctuate. In particular, Flanagan modelled the evaporation as a sequence of emissions, each of which changes the super-center-of-mass charges by a random amount of Planck size, and found fluctuations that grow as $\ln(M_i/M)$, with coefficients of order unity that he took to fall exponentially at high multipole order \cite{flanagan21a}.

In this paper we compute the memory of Hawking radiation from first principles. We consider the complete evaporation of a Schwarzschild black hole, described adiabatically by the outgoing Vaidya geometry, quantize the radiated fields on this background, and use the supermomentum constraint at null infinity as an operator identity at first order in Newton's constant. The mean memory vanishes exactly, for a hole at rest, for a moving hole and for a hole carrying supertranslation hair. The memory itself is a zero-mean random field on the celestial sphere, close to Gaussian, whose covariance, or angular power spectrum, we compute in closed form in terms of the greybody factors. Its sky-averaged mean square grows as $\ln(M_0/M_{\rm end})$ with a coefficient that measures how hard the Hawking spectrum is, and which we evaluate numerically for the scalar, the Weyl fermion, the photon, the graviton and the Standard Model content. The Hawking gravitons enter only through their energy flux, as the nonlinear memory of the gravitational channel. We then examine the robustness of the result: we show that the angular shot noise survives a measurement switched on and off at finite retarded times, we compute the correlations that energy and momentum conservation impose through the recoil of the hole, and we discuss what typicality does and does not imply for the correlations that purify the radiation. The Planck-scale end point of the evaporation turns out to be the main remaining uncertainty.

The physical picture underlying the calculation is the following. Each Hawking quantum is detected at a point of the celestial sphere, so the radiated energy pattern is a sum of point-like contributions, and its multipoles of every order fluctuate with the same shot-noise variance. The supermomentum constraint turns this angular shot noise into a random supertranslation of the final vacuum. After the evaporation, the supertranslation labels of the soft gravitational sector are therefore correlated with the directions of the emitted quanta, which is the null-infinity form of the hard--soft correlations of the soft-hair program. Whether these correlations take the form of entanglement in a coherent superposition of supertranslated vacua or of a classical mixture depends on the joint state of the radiation, which the covariance computed here does not fix. Compared with the estimate of Ref.~\cite{flanagan21a}, our calculation fixes the coefficient of the logarithm and shows that the angular spectrum falls as a power, $L^{-8}$ per mode, rather than exponentially, because the memory is set by the multipoles of the radiated energy, which is quadratic in the field, and not by the partial waves of the field itself.

The rest of the paper is organized as follows. In Sec.~\ref{sec:setup}, we introduce the evaporating geometry and derive the relation between the memory and the radiated energy from the supermomentum constraint. In Sec.~\ref{sec:mean}, we show that the mean memory vanishes. Section~\ref{sec:fluct} is devoted to the quantum fluctuations of the radiated energy in the Unruh state, including measurements of finite duration. In Sec.~\ref{sec:accum}, we accumulate the fluctuations over the evaporation and evaluate the rms memory for a scalar field. Section~\ref{sec:species} extends the calculation to all spins and to the Standard Model. In Sec.~\ref{sec:corr}, we include the correlations among the Hawking quanta. In Sec.~\ref{sec:disc}, we compare our results with earlier estimates and discuss their implications, and Sec.~\ref{sec:concl} contains our conclusions. 

Identities on the sphere and details of the numerical calculations are provided in the Appendices. We use units $G=\hbar=c=1$ unless stated otherwise, so that lengths are in units of $\ell_{\rm Pl}=\sqrt{\hbar G/c^3}$ and masses in units of $m_{\rm Pl}=\sqrt{\hbar c/G}$, and the signature $(-,+,+,+)$.

\section{Memory from the supermomentum constraint}\label{sec:setup}

\subsection{The evaporating black hole}
Far from the hole, the evaporating geometry is described by the outgoing Vaidya metric
\begin{equation}\label{eq:vaidya}
\dd s^2=-\Big(1-\frac{2M(u)}{r}\Big)\dd u^2-2\,\dd u\,\dd r+r^2\gamma_{AB}\,\dd\Theta^A\dd\Theta^B ,
\end{equation}
where $\gamma_{AB}$ is the metric of the unit sphere with coordinates $\Theta^A=(\theta,\varphi)$, covariant derivative $D_A$ and Laplacian $D^2$. Its only nonvanishing Einstein tensor component is $G_{uu}=-2M'(u)/r^2$, an outgoing null flux with $4\pi r^2T_{uu}=-M'(u)\ge0$. Near the horizon the same process is described by an ingoing Vaidya region with a negative-energy influx carried by the Hawking partners; that region is not needed here, since the memory is read off at future null infinity $\scri$ and the outgoing quantum state is fixed by the quasi-stationary Hawking calculation of Sec.~\ref{sec:fluct}.

The description is adiabatic. With $\Thaw=1/(8\pi M)$ and the mass-loss law $\dd M/\dd u=-\alpha/M^2$ derived in Sec.~\ref{sec:accum}, the fractional change of the temperature per thermal time is
\begin{equation}\label{eq:adiab}
\frac{|\dd\Thaw/\dd u|}{\Thaw^2}=\frac{8\pi\alpha}{M^2},
\end{equation}
which, with $\alpha=7.439\times10^{-5}$ for a single scalar field, is below $10^{-2}$ for $M\gtrsim0.43\,m_{\rm Pl}$, and with the Standard Model content for $M\gtrsim3.3\,m_{\rm Pl}$ (Sec.~\ref{sec:SM}). Adiabaticity, however, says nothing about quantum-gravity corrections, which become important near the Planck mass on their own. Our results are therefore controlled for $M_0\gg\Mend\gg m_{\rm Pl}$, and setting $\Mend=m_{\rm Pl}$ in the numbers below is an extrapolation.

We first consider a single massless, minimally coupled real scalar field $\phi$, with stress tensor $T_{\mu\nu}=\partial_\mu\phi\,\partial_\nu\phi-\frac12g_{\mu\nu}(\partial\phi)^2$, as the only radiated field; Sec.~\ref{sec:species} adds the other species. Near $\scri$, $\phi=\hat\phi(u,\Theta)/r+O(r^{-2})$. Since $\partial_r\phi=O(r^{-2})$, $\partial_A\phi=O(r^{-1})$ and $g^{uu}=0$, the trace term falls off as $r^{-3}$ and
\begin{equation}\label{eq:Tuu}
\lim_{r\to\infty}r^2T_{uu}=(\partial_u\hat\phi)^2 ,
\end{equation}
the energy radiated per unit retarded time and solid angle.

\subsection{Bondi data and the supermomentum constraint}
In Bondi gauge an asymptotically flat metric near $\scri$ takes the form \cite{bondi62,sachs62}
\begin{align}\label{eq:bondi}
\dd s^2={}&-\dd u^2-2\dd u\,\dd r+r^2\gamma_{AB}\dd\Theta^A\dd\Theta^B+\frac{2m_B}{r}\dd u^2\nonumber\\
&+rC_{AB}\dd\Theta^A\dd\Theta^B+D^BC_{AB}\,\dd u\,\dd\Theta^A+\cdots,
\end{align}
with Bondi mass aspect $m_B(u,\Theta)$, symmetric traceless shear $C_{AB}(u,\Theta)$ and news $N_{AB}=\partial_uC_{AB}$. The $uu$ component of Einstein's equation at order $r^{-2}$ is the supermomentum constraint \cite{sz16,strominger17}
\begin{equation}\label{eq:constraint}
\partial_um_B=\frac14D^AD^BN_{AB}-\frac18N_{AB}N^{AB}-4\pi\lim_{r\to\infty}r^2T_{uu}.
\end{equation}
The displacement memory is the change of the shear between the early and late nonradiative eras,
\begin{equation}\label{eq:memorydef}
\Delta C_{AB}(\Theta)=C_{AB}(u\to+\infty,\Theta)-C_{AB}(u\to-\infty,\Theta).
\end{equation}

Integrating Eq.~\eqref{eq:constraint} over all retarded time gives
\begin{equation}\label{eq:integrated}
\Delta m_B=\frac14D^AD^B\Delta C_{AB}-\frac18\!\int\!\dd u\,N_{AB}N^{AB}-4\pi\Ecal(\Theta),
\end{equation}
where
\begin{equation}\label{eq:Ecal}
\Ecal(\Theta)=\int\dd u\,(\partial_u\hat\phi)^2,\qquad\oint\Ecal\,\dd\Omega=E_{\rm rad},
\end{equation}
is the scalar energy radiated per unit solid angle. The two ends are fixed by the physics: at early retarded times the spacetime near $\scri$ is that of a Schwarzschild black hole at rest, with $m_B=M_0$ in every direction, while after the complete evaporation it is Minkowski space, with $m_B=0$. The classical news that accompanies the slow build-up of the memory is itself of first order in $G$, so its contribution to $\int N_{AB}N^{AB}\dd u$ is of second order and can be dropped. The Hawking gravitons are different: they are quantum fluctuations of $C_{AB}$ whose energy flux is of the same order as that of the scalar quanta, and we include them in Sec.~\ref{sec:graviton}. If the evaporation instead stopped at a remnant of mass $\Mend$, possibly moving, the end-point term $\Delta m_B$ would contribute to the multipoles $L\ge2$ as well \cite{tolish14b}; we return to the end point in Sec.~\ref{sec:accum}. For complete evaporation, in the scalar model Eq.~\eqref{eq:integrated} reduces to
\begin{equation}\label{eq:memoryconstraint}
\frac14D^AD^B\Delta C_{AB}=-M_0+4\pi\,\Ecal(\Theta).
\end{equation}

\subsection{Electric potential and multipoles}
Any symmetric traceless tensor on the sphere can be decomposed into electric and magnetic parts,
\begin{equation}\label{eq:EB}
\begin{split}
\Delta C_{AB}={}&\big(2D_AD_B-\gamma_{AB}D^2\big)\Delta\Psi\\
&+\big(\epsilon_A{}^CD_CD_B+\epsilon_B{}^CD_CD_A\big)\Delta\Phi .
\end{split}
\end{equation}
The double divergence annihilates the magnetic term, while on the electric term it gives (Appendix~\ref{app:sphere})
\begin{equation}\label{eq:DD}
D^AD^B\big(2D_AD_B-\gamma_{AB}D^2\big)\Delta\Psi=D^2\big(D^2+2\big)\Delta\Psi .
\end{equation}
Equation~\eqref{eq:memoryconstraint} therefore constrains only the electric potential. The magnetic part is not sourced by the radiated flux: null memory is always of electric type, and a magnetic displacement memory requires a spacetime that is not stationary at early or late times, or source-free radiation entering from past null infinity \cite{madler16,satishchandran19}. For the stationary end states and the absence of incoming radiation assumed here, $\Delta\Phi=0$, and the electric memory is the complete displacement memory. The angular momentum carried by the individual quanta changes the angular momentum aspect, at the next order in $1/r$, and the associated spin memory, but not $\Delta C_{AB}$. Expanding $\Delta\Psi=\sum_{LM}\Delta\Psi_{LM}Y_{LM}$ and $\Ecal=\sum_{LM}\Ecal_{LM}Y_{LM}$ in orthonormal spherical harmonics, and using $D^2(D^2+2)Y_{LM}=\lambda_LY_{LM}$ with
\begin{equation}\label{eq:lambdaL}
\lambda_L\equiv(L-1)L(L+1)(L+2),
\end{equation}
Eq.~\eqref{eq:memoryconstraint} becomes, multipole by multipole,
\begin{align}
L=0:&\quad E_{\rm rad}=\sqrt{4\pi}\,\Ecal_{00}=M_0,\label{eq:L0}\\
L=1:&\quad\Ecal_{1M}=0,\label{eq:L1}\\
L\ge2:&\quad\Delta\Psi_{LM}=\frac{16\pi\,\Ecal_{LM}}{\lambda_L}.\label{eq:keyrelation}
\end{align}
Equations~\eqref{eq:L0} and \eqref{eq:L1} express energy and momentum conservation for a hole that starts at rest and disappears. They hold exactly only when four-momentum is conserved: in the quasi-free description of Sec.~\ref{sec:fluct}, in which the hole is held fixed, $\Ecal_{00}$ and $\Ecal_{1M}$ fluctuate, and Sec.~\ref{sec:recoilmodel} restores the conservation laws through the recoil of the hole. Equation~\eqref{eq:keyrelation} is the flux contribution to the electric memory, and it is the quantity we compute. With units restored, $\Delta\Psi_{LM}=16\pi G\,\Ecal_{LM}/(c^4\lambda_L)$ is a length, like $C_{AB}$. Since $\Delta C_{AB}$ is generated from $\Delta\Psi$ by a supertranslation of the vacuum, $\Delta\Psi$ is the supertranslation that relates the final vacuum to the initial one \cite{sz16,compere16a}, and Eq.~\eqref{eq:keyrelation} states that this supertranslation is fixed, multipole by multipole, by the angular distribution of the energy radiated by the hole.

\section{Vanishing of the mean memory}\label{sec:mean}

Before turning to the fluctuations, we show that the expectation value of the memory vanishes in three physically distinct situations.
\begin{enumerate}
\item{\bf\emph{A hole at rest:}} The background and the Unruh state are invariant under rotations, so $\langle\Ecal(\Theta)\rangle$ is the same in every direction and $\langle\Ecal_{LM}\rangle=0$ for $L\ge1$; this is verified explicitly in Eq.~\eqref{eq:meanE} below. By Eq.~\eqref{eq:keyrelation}, $\langle\Delta\Psi_{LM}\rangle=0$ and hence $\langle\Delta C_{AB}\rangle=0$.

\item{\bf\emph{A moving hole:}} A Schwarzschild black hole moving with velocity $\bm v$ has Bondi mass aspect $m_B=M\mathcal D^3$, with Doppler factor $\mathcal D(\Theta)=[\gamma(1-\bm v\cdot\bm n)]^{-1}$, so that $\oint m_B\,\dd\Omega/4\pi=\gamma M$ and $\oint\bm n\,m_B\,\dd\Omega/4\pi=\gamma M\bm v$. If it radiates isotropically in its rest frame, each quantum is Doppler shifted by $\mathcal D$ and solid angles are compressed by $\mathcal D^{-2}$, so that the energy radiated per unit solid angle is $4\pi\Ecal=M\mathcal D^3=m_B(-\infty)$. The right-hand side of the integrated constraint then vanishes in every multipole: boosting a radiation pattern that leaves no memory leaves no memory.

\item{\bf\emph{A supertranslated hole:}} Let the hole carry supertranslation hair $f(\Theta)$, constant in time after it has been implanted, for instance by a null shock wave, and take the initial cut after the shock, so that only the evaporation lies between the two cuts. To first order in $f$ the data at $\scri$ are those of the hairless hole with $u\to u-f(\Theta)$, and for a hair that is constant in time the Hawking spectrum is unchanged \cite{compere19}; a flow-induced, time-dependent supertranslation can instead modify the temperature \cite{chiang20}. The radiated flux is then $F_0(u-f(\Theta))$, and $\Ecal(\Theta)=\int\dd u\,F_0(u-f)=\int\dd u\,F_0(u)$, so that the hair drops out of the radiated energy. It shifts $C_{AB}(\pm\infty)$ by the same amount, which cancels in $\Delta C_{AB}$. The hair is memory left at null infinity by the implanting shock, not by the Hawking flux.
\end{enumerate}
In all three cases what remains are the fluctuations of the radiated energy, to which we now turn.

\section{Quantum fluctuations of the radiated energy}\label{sec:fluct}

The mean memory vanishes because, on average, the hole sends equal energy in every direction. The individual quanta, however, do not know about this average. In this section we compute how strongly the multipoles $\Ecal_{LM}$ of the radiated energy fluctuate in the Hawking state, first for a long measurement on a periodic time grid, which makes the algebra transparent, and then for a measurement switched on and off smoothly at finite retarded times.

\subsection{The field at null infinity and the Unruh state}
The radiation field is expanded in outgoing modes at $\scri$,
\begin{equation}\label{eq:modes}
\hat\phi(u,\Theta)=\sum_{lm}\int_0^\infty\frac{\dd\omega}{\sqrt{4\pi\omega}}\Big[b_{\omega lm}\,\ee^{-i\omega u}Y_{lm}(\Theta)+\text{h.c.}\Big],
\end{equation}
with $[b_{\omega lm},b^\dagger_{\omega'l'm'}]=\delta(\omega-\omega')\delta_{ll'}\delta_{mm'}$. The normalization follows from the symplectic structure of radiative data at null infinity \cite{ashtekar81}, $(f,g)=i\int\dd u\,\dd\Omega\,(f^*\partial_ug-g\,\partial_uf^*)$, for which the modes $\ee^{-i\omega u}Y_{lm}/\sqrt{4\pi\omega}$ are delta normalized. It is convenient to work first on a window $0\le u\le T$, with $T$ much longer than the thermal time $1/\Thaw$, and discrete frequencies $\omega_j=2\pi j/T$; the modes then become $b_{jlm}$ with $[b_{jlm},b^\dagger_{j'l'm'}]=\delta_{jj'}\delta_{ll'}\delta_{mm'}$.

In the Unruh state \cite{unruh76} each outgoing mode is a superposition of a wave that emerged from the horizon region and a wave that came in from past null infinity and was reflected by the potential barrier, $b_{jlm}=t_l\,a^{\rm H}_{jlm}+r_l\,a^{\rm in}_{jlm}$, with $|t_l|^2+|r_l|^2=1$. The transmission probability $\Gamma_l(\omega)=|t_l|^2$ is the greybody factor. The horizon modes are thermally populated at the Hawking temperature and the incoming modes are in their vacuum \cite{hawking75,wald75}. Both are Gaussian and independent, so a beam splitter that mixes them produces outgoing modes in a Gaussian state with
\begin{equation}\label{eq:occupation}
\langle b^\dagger_{jlm}b_{j'l'm'}\rangle=n_l(\omega_j)\delta_{jj'}\delta_{ll'}\delta_{mm'},\quad n_l(\omega)=\frac{\Gamma_l(\omega)}{\ee^{\omega/\Thaw}-1},
\end{equation}
and $\langle b\,b\rangle=0$.

\subsection{Energy multipoles and their variance}
The multipoles of the radiated energy are the operators $\Ecal_{LM}=\int_0^T\dd u\oint\dd\Omega\,Y^*_{LM}\,{:}(\partial_u\hat\phi)^2{:}$, with normal ordering with respect to the $b$ modes. Writing $\partial_u\hat\phi=A+A^\dagger$, with $A$ the positive-frequency part, the terms $A^2$ and $A^{\dagger2}$ oscillate as $\ee^{\mp i(\omega_j+\omega_k)u}$ and integrate to zero over the periodic window. What remains is
\begin{equation}\label{eq:Eresult}
\Ecal_{LM}=\sum_j\omega_j\sum_{lm,l'm'}\Gcal^{LM}_{lm,l'm'}\,b^\dagger_{jlm}b_{jl'm'},
\end{equation}
where $\Gcal^{LM}_{lm,l'm'}=\oint Y^*_{LM}Y^*_{lm}Y_{l'm'}\,\dd\Omega$ is a Gaunt coefficient. For $L=0$ this is simply the total energy of the quanta divided by $\sqrt{4\pi}$. With the addition theorem $\sum_m|Y_{lm}|^2=(2l+1)/4\pi$ the mean values are
\begin{equation}\label{eq:meanE}
\langle\Ecal_{LM}\rangle=\sum_{j,l}\omega_jn_l(\omega_j)\frac{2l+1}{4\pi}\oint Y^*_{LM}\,\dd\Omega=0,
\end{equation}
for $L\ge1$, as anticipated in Sec.~\ref{sec:mean}.

The variance of an operator bilinear in Gaussian modes follows from Wick's theorem. For $Q=\sum_{ab}K_{ab}b^\dagger_ab_b$ with $\langle b^\dagger_ab_b\rangle=n_a\delta_{ab}$ and $\langle bb\rangle=0$, the only connected contraction gives
\begin{equation}\label{eq:wick}
\langle Q^\dagger Q\rangle-|\langle Q\rangle|^2=\sum_{ab}|K_{ab}|^2\,n_b(1+n_a),
\end{equation}
the multimode version of the familiar $\langle n^2\rangle-\langle n\rangle^2=n(1+n)$. Applied to Eq.~\eqref{eq:Eresult}, the angular part reduces to
\begin{equation}\label{eq:SL}
S^L_{ll'}\equiv\sum_{m,m'}\big|\Gcal^{LM}_{lm,l'm'}\big|^2=\frac{(2l+1)(2l'+1)}{4\pi}\threej{L}{l}{l'}{0}{0}{0}^2,
\end{equation}
which is independent of $M$, as rotational invariance requires (Appendix~\ref{app:sphere}). Taking $T\to\infty$ with $\sum_j\to T\int\dd\omega/2\pi$, the variance grows linearly with the duration, $\Var(\Ecal_{LM})=T\,v_L$, with the rate
\begin{equation}\label{eq:vL}
v_L=\int_0^\infty\frac{\dd\omega}{2\pi}\,\omega^2\sum_{l,l'}S^L_{ll'}\,n_{l'}(\omega)\big[1+n_l(\omega)\big].
\end{equation}
The energy multipoles therefore perform a random walk in time.

\subsection{Angular shot noise}
The structure of Eq.~\eqref{eq:vL} becomes clear once the Bose factors $n_l$ in the square bracket are neglected. The $3j$ symbols obey $\sum_l(2l+1)\threej{L}{l}{l'}{0}{0}{0}^2=1$, so that
\begin{equation}\label{eq:shot}
v_L\simeq\bar v\equiv\frac{1}{4\pi}\sum_{l'}(2l'+1)\int_0^\infty\frac{\dd\omega}{2\pi}\,\omega^2n_{l'}(\omega),
\end{equation}
the same for every $L$. This is $1/4\pi$ times the rate at which $\sum\omega^2$ accumulates over the emitted quanta, and it has a transparent meaning. A quantum of energy $\omega$ that arrives in a uniformly random direction $\bm n$ contributes $\Ecal(\Theta)=\omega\,\delta^2(\Theta,\bm n)$, hence $\Ecal_{LM}=\omega Y^*_{LM}(\bm n)$ and $\langle|\Ecal_{LM}|^2\rangle=\omega^2/4\pi$. Independent quanta add their variances. The flux of a black hole at rest is isotropic on average, but it reaches the celestial sphere as a shower of points, and the multipoles of a shower of points fluctuate equally at all angular scales. The terms with $n_l$ are Bose corrections; we shall see that they change the memory by about $10^{-5}$.

It is worth stressing that the field partial waves $l$ and the measured multipole $L$ play very different roles here. The greybody factors suppress high partial waves exponentially, and indeed more than $99.7\%$ of the scalar power is carried by $l=0$ and $1$. Nevertheless the energy pattern has a flat spectrum in $L$, because $\Ecal$ is quadratic in the field and the sum over the unoccupied partner wave $l$ in Eq.~\eqref{eq:vL} runs over all channels. In the extreme case in which only the s wave is populated, the occupied wave $l'=0$ couples only to the partner $l=L$, since $S^L_{L0}=1/4\pi$, and Eq.~\eqref{eq:vL} gives exactly $v_L=\bar v$ for all $L\ge1$.

\subsection{Finite detection windows}\label{sec:window}
The periodic grid removes the pair terms $A^2$ and $A^{\dagger2}$ exactly. A measurement that is switched on and off at finite retarded times keeps them, and since a pair term can create two quanta even from the vacuum, one may worry that the flat angular spectrum is an artefact of the periodic box. We now show that it is not.

Let a real response $w(u)$ weight the flux, $\Ecal_{LM}[w]=\int\dd u\,w(u)\oint Y_{LM}\,{:}(\partial_u\hat\phi)^2{:}$, with Fourier transform $\tilde w(\nu)=\int\dd u\,\ee^{i\nu u}w(u)$. In this subsection we use real harmonics, so that the Gaunt coefficient $G_{ab}=\oint Y_{LM}Y_{lm}Y_{l'm'}$ is real and symmetric and still satisfies $\sum_{mm'}G_{ab}^2=S^L_{ll'}$. With continuum modes, $a=(\omega,l,m)$ and $b=(\omega',l',m')$,
\begin{align}\label{eq:Ewop}
\Ecal_{LM}[w]={}&\int_{ab}\frac{\sqrt{\omega\omega'}}{2\pi}G_{ab}\Big\{\tilde w(\omega-\omega')\,b^\dagger_ab_b\nonumber\\
&-\tfrac12\tilde w(-\omega-\omega')\,b_ab_b\nonumber\\
&-\tfrac12\tilde w(\omega+\omega')\,b^\dagger_ab^\dagger_b\Big\}.
\end{align}
In the Hawking state the number term contributes the weight $n_a(1+n_b)$ to the variance, with kernel $|\tilde w(\omega-\omega')|^2$, while the pair terms contribute $\frac12[(1+n_a)(1+n_b)+n_an_b]$ with kernel $|\tilde w(\omega+\omega')|^2$; the mixed contraction vanishes since $\langle bb\rangle=0$. The pair term has a vacuum part, $\frac12$, whose variance grows without bound with the number of partial waves kept, because the vacuum two-point function of $\hat\phi$ at $\scri$ is local in angle, $\langle\hat\phi(u,\Theta)\hat\phi(u',\Theta')\rangle_0=-\frac1{4\pi}\ln(u-u'-i0)\,\delta^2(\Theta,\Theta')$ up to a constant. This variance belongs to the detector rather than to the radiation, so we subtract it at a common angular cutoff and define the Hawking excess $V_L[w]$. For the completed memory, $w=1$, the pair terms vanish identically and no subtraction is needed. After subtraction, the pair weight $\frac12(n_a+n_b)+n_an_b$ integrates against a symmetric kernel to the same $n_a(1+n_b)$ as the number term, and we find
\begin{align}\label{eq:VLw}
V_L[w]=\sum_{ll'}S^L_{ll'}\!\int_0^\infty\!\!\!\int_0^\infty&\frac{\dd\omega\,\dd\omega'}{(2\pi)^2}\,\omega\omega'\,n_l(\omega)\big[1+n_{l'}(\omega')\big]\nonumber\\
&\times\Big[|\tilde w(\omega-\omega')|^2+|\tilde w(\omega+\omega')|^2\Big].
\end{align}

Two facts now settle the question. First, Parseval's theorem for $Y_{LM}Y_{lm}$ in the basis $Y_{l'm'}$ gives $\sum_{l'}S^L_{ll'}=(2l+1)/4\pi$ for every $L$, so the part of Eq.~\eqref{eq:VLw} linear in $n$,
\begin{equation}\label{eq:Aw}
A[w]=\frac1{4\pi}\int_0^\infty\frac{\dd\omega}{(2\pi)^2}\,\omega N(\omega)I_w(\omega),
\end{equation}
with $N=\sum_l(2l+1)n_l$ and $I_w(\omega)=\int_0^\infty\dd\omega'\,\omega'[|\tilde w(\omega-\omega')|^2+|\tilde w(\omega+\omega')|^2]$, is the same at every $L$, while the bunching term needs two occupied partial waves with $l+l'\ge L$ and vanishes as $L\to\infty$. Second, writing $I_w(\omega)=\int\dd\nu\,|\omega-\nu||\tilde w(\nu)|^2$ and using Parseval's theorem,
\begin{equation}\label{eq:Iw}
I_w(\omega)=2\pi\omega T_{\rm eff}+2\int_\omega^\infty\dd\nu\,(\nu-\omega)|\tilde w(\nu)|^2,
\end{equation}
with $T_{\rm eff}=\int w^2\dd u$. The first term reproduces exactly the stationary shot noise $T_{\rm eff}\bar v$; the second is a non-negative switching correction. By the Cauchy--Schwarz inequality it is bounded,
\begin{equation}\label{eq:switchbound}
0\le\frac{A[w]}{T_{\rm eff}\bar v}-1\le\frac{\alpha M}{4\pi\bar c}\,\frac{\|w'\|_2}{\|w\|_2},
\end{equation}
where $\alpha$ and $\bar c$ are the dimensionless emission coefficients of Sec.~\ref{sec:accum}. For the smooth switch $w_T(u)=\sin^4(\pi u/T)$ on $0<u<T$ one has $T_{\rm eff}=35T/128$ and $\|w_T'\|_2/\|w_T\|_2=4\pi/(\sqrt7\,T)$, and the bound becomes $31.5\,M/T$. This is generous. Since $|\tilde w_T|^2$ falls as $\nu^{-10}$ beyond $\nu\sim1/T$, the correction is controlled by frequencies $\omega\lesssim1/T$, where greybody suppression gives $N(\omega)\simeq2M\omega/\pi$. Evaluating Eq.~\eqref{eq:Aw} with our greybody factors we find $7.5\times10^{-3}$, $1.0\times10^{-6}$ and $1.1\times10^{-10}$ for $T/M=10^2$, $10^3$ and $10^4$, approaching $2.7/(\Thaw T)^4$. This quartic law concerns the shot term $A[w]$. The Bose term of Eq.~\eqref{eq:VLw} is a smooth spectral convolution and acquires a switching correction of relative order $(M/T)^2$; for $L=2$ we find $-0.018\,(M/T)^2$ relative to $T_{\rm eff}\bar v$, below $2\times10^{-8}$ for $T\ge10^3M$. The angular shot noise is therefore a property of the radiation, not of the way it is measured; a detector of finite angular resolution simply multiplies the spectrum by its beam factor. A sharp top hat, by contrast, has $|\tilde w|^2\propto\nu^{-2}$ and a logarithmically divergent $I_w$, so physical detectors must be switched smoothly.

Finally, a measurement of the shear between two cuts at which radiation is still arriving also sees the Bondi mass aspect: multiplying Eq.~\eqref{eq:constraint} by $w$ and integrating by parts gives $\lambda_L\Delta\Psi_{LM}[w]=16\pi\Ecal_{LM}[w]-4\int\dd u\,w'\,m_{B,LM}$. For $w=1$ the last term is replaced by the boundary term $4\Delta m_{B,LM}$, which vanishes when both ends are nonradiative and isotropic.

\section{Accumulation over the evaporation}\label{sec:accum}

\subsection{From one stage to the whole lifetime}
The radial equation depends on $\omega$ and $M$ only through $x=M\omega$, so that $n_l$ is a function of $x$ alone. It is therefore natural to define the dimensionless numbers
\begin{align}
\alpha&=\sum_l(2l+1)\int_0^\infty\frac{\dd x}{2\pi}\,x\,n_l(x),\label{eq:alphadef}\\
c_L&=\int_0^\infty\frac{\dd x}{2\pi}\,x^2\sum_{ll'}S^L_{ll'}\,n_{l'}(x)\big[1+n_l(x)\big],\label{eq:cLdef}
\end{align}
and $\bar c$, the shot-noise value of $c_L$. The radiated power is then $P=\alpha/M^2$ \cite{page76} and the variance rate is $v_L=c_L/M^3$.

The rate $v_L$ is the zero-frequency power of the flux fluctuations in the stationary state. It already contains the correlations between quanta emitted at different times, which decay on the thermal time scale, and Sec.~\ref{sec:window} shows that in a stationary state the variance of a response varying slowly compared with $1/\Thaw$ is $\int\dd u\,w^2v_L$, without any assumption of independent windows. For the evaporating hole we assume, in addition, that the state is locally the stationary Unruh state of the instantaneous mass, with corrections controlled by the adiabaticity parameter~\eqref{eq:adiab}. With $w=1$, $v_L$ then follows the slowly changing mass. In the single-species model $\dd M/\dd u=-\alpha/M^2$, so that $\dd u=-M^2\dd M/\alpha$ and
\begin{equation}\label{eq:varlog}
\Var_{\rm tot}(\Ecal_{LM})=\int\dd u\,\frac{c_L}{M(u)^3}=\frac{c_L}{\alpha}\ln\frac{M_0}{\Mend}.
\end{equation}
Every e-fold of mass contributes the same amount. This has a simple origin: per e-fold the number of quanta falls as $M^2$, while the square of their energy grows as $M^{-2}$. Late and hot stages therefore count exactly as much as early and cool ones, and the end point $\Mend\sim m_{\rm Pl}$, where the semiclassical description stops, enters only through the logarithm. Changing $\Mend$ by a factor $\ee$ changes the result for a solar-mass hole by about $1\%$.

The final Planck-scale stage is a separate matter, and it is the main uncertainty of our numbers. Its contribution depends on how the last energy $\Mend$ is released, which energy--momentum conservation alone does not fix. An isotropic continuum burst in the rest frame of the hole adds almost nothing. Two back-to-back quanta of energy $\Mend/2$ have the same four-momentum but give $\Ecal_{LM}=\Mend Y^*_{LM}(\bm n)$ for even $L$, and with the telescoping sum of Eq.~\eqref{eq:telescope} restricted to even $L$, which equals $\frac14$, they add $4(\Mend/m_{\rm Pl})^2\lPl^2$ to $\langle\Delta C^2_\rms\rangle$. A remnant would add the end-point term of Eq.~\eqref{eq:integrated}. With $\Mend=m_{\rm Pl}$ the end point can therefore change the mean-square memory of a solar-mass hole by about $5\%$, and that of a $10^{15}$\,g hole by about $10\%$.

\subsection{The rms memory}
The electric tensor harmonics $X^{(LM)}_{AB}=(2D_AD_B-\gamma_{AB}D^2)Y_{LM}$ are orthogonal with norm $2\lambda_L$ (Appendix~\ref{app:sphere}). The sky average of the squared memory is therefore
\begin{equation}\label{eq:skyaverage}
\frac{1}{4\pi}\oint\dd\Omega\,\frac12\Delta C_{AB}\Delta C^{AB}=\frac1{4\pi}\sum_{L\ge2,M}\lambda_L|\Delta\Psi_{LM}|^2,
\end{equation}
which is $r^2$ times the sky-averaged square of the strain memory, $\Delta h_+^2+\Delta h_\times^2$. Combining Eqs.~\eqref{eq:keyrelation} and \eqref{eq:varlog}, and restoring units, we obtain our main formula,
\begin{equation}\label{eq:final}
\big\langle\Delta C^2_\rms\big\rangle=K\ln\frac{M_0}{\Mend}\;\lPl^2,\qquad K=64\pi\sum_{L\ge2}\frac{2L+1}{\lambda_L}\,\frac{c_L}{\alpha}.
\end{equation}
In the shot-noise limit $c_L=\bar c$, and the telescoping identity
\begin{equation}\label{eq:telescope}
\frac{2L+1}{\lambda_L}=\frac12\Big[\frac1{(L-1)L}-\frac1{(L+1)(L+2)}\Big],
\end{equation}
so that $\sum_{L\ge2}(2L+1)/\lambda_L=1/3$, gives $K\simeq(64\pi/3)\,\bar c/\alpha$, with the quadrupole carrying $(5/24)/(1/3)=62.5\%$ of the total. Since $(4\pi\bar c/\alpha)\ln(M_0/\Mend)$ is the sum of $\omega^2$ over all emitted quanta, an equivalent and rather intuitive form, for the expectation value, is
\begin{equation}\label{eq:classical}
\big\langle\Delta C^2_\rms\big\rangle\simeq\frac{16}{3}\Big(\frac{G}{c^4}\Big)^2\Big\langle\sum_{\rm quanta}(\hbar\omega)^2\Big\rangle .
\end{equation}
The memory is a sum of contributions from some $4.5\,(M_0/m_{\rm Pl})^2$ independent quanta, about $3.7\times10^{76}$ for a solar mass. $\Delta\Psi$ is a zero-mean random field on the celestial sphere with covariance $\langle\Delta\Psi_{LM}\Delta\Psi^*_{L'M'}\rangle=\delta_{LL'}\delta_{MM'}C^\Psi_L$ and angular power spectrum
\begin{equation}\label{eq:spectrum}
C^\Psi_L\equiv\langle|\Delta\Psi_{LM}|^2\rangle=\frac{(16\pi)^2}{\lambda_L^2}\,\frac{c_L}{\alpha}\ln\frac{M_0}{\Mend}\;\lPl^2,
\end{equation}
which falls as $L^{-8}$ at large $L$. The field is close to, but not exactly, Gaussian. In the independent-shot approximation the cumulant of order $q$ of $\Ecal_{LM}$ is proportional to $\sum\omega^q\propto\int M^{1-q}\dd M$, which for $q\ge3$ is dominated by the last e-folds rather than suppressed by the large number of quanta. For the quadrupole of a solar-mass scalar hole the normalized skewness of $\Ecal_{20}$ is $(2\sqrt5/7)\langle\sum\omega^3\rangle/\langle\sum\omega^2\rangle^{3/2}\approx4\times10^{-4}$. We therefore characterize the memory by its mean and covariance.

\subsection{Numerical evaluation for the scalar}
\begin{figure}[t]
\centering
\includegraphics[width=0.85\textwidth]{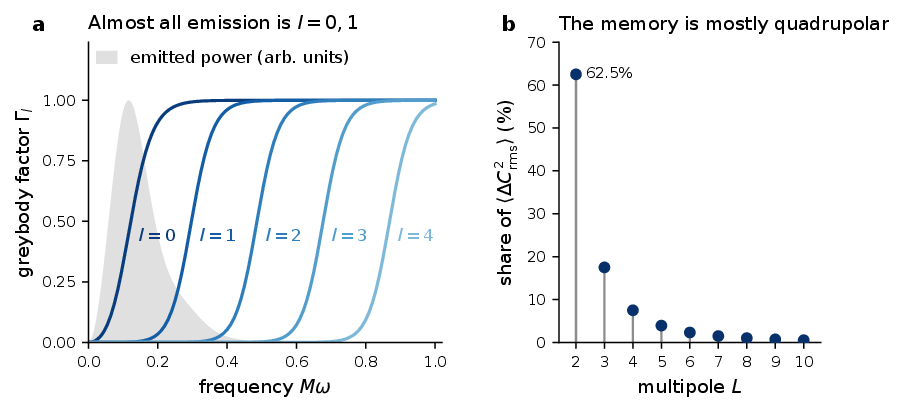}
\caption{(a) Greybody factors $\Gamma_l$ of a massless scalar on Schwarzschild for $l=0$ to $4$ (darker for lower $l$); grey: emitted power per unit $M\omega$, scaled to its peak. (b) Share of the mean-square memory carried by multipole $L$; the quadrupole carries $62.5\%$, and the shares follow the shot-noise weights of Eq.~\eqref{eq:telescope}.}
\label{fig:scalar}
\end{figure}

We computed the greybody factors by integrating the Regge--Wheeler equation for $l=0,\dots,8$ on $280$ frequencies with $M\omega\in[10^{-3},1.2]$; the method and its checks are described in Appendix~\ref{app:numerics}. The resulting coefficients are collected in Table~\ref{tab:scalar} and the greybody factors are shown in Fig.~\ref{fig:scalar}. The power is $\alpha=7.439\times10^{-5}$, of which $90\%$ is carried by the s wave; scalar emission from Schwarzschild and Kerr black holes has also been studied in Refs.~\cite{chambers97,taylor98}. Bose enhancement is negligible for the memory: $c_L$ exceeds $\bar c$ by $1.6\times10^{-5}$ for $L=2$ and by less for higher $L$, so that $K$ exceeds its shot-noise value by $1.0\times10^{-5}$. It matters only for the monopole ($1.2\%$), which carries no memory. We find
\begin{equation}\label{eq:K0}
K=0.804,
\end{equation}
so that a solar-mass black hole ($\ln(M_\odot/m_{\rm Pl})=87.4$) leaves $\Delta C_\rms=8.4\,\lPl\approx1.4\times10^{-34}$\,m, and a hole of $10^{15}$\,g leaves $6.0\,\lPl$.

\begin{table}[t]
\caption{Emission of a massless scalar by a Schwarzschild black hole and the resulting memory coefficients. $c_L/\alpha$ equals $0.011995$ for all $L\ge2$ to the digits shown, and the row ``shares of $L=2,3,4,5$'' gives the share of $\langle\Delta C^2_\rms\rangle$ carried by each multipole.}
\label{tab:scalar}
\begin{center}
\begin{tabular}{lc}
\hline\hline
$\alpha$ (power $P=\alpha\,\hbar c^6/G^2M^2$) & $7.439\times10^{-5}$\\
share of power in $l=0,1,2$ & $90.1\%$, $9.66\%$, $0.26\%$\\
mean energy per quantum, $M\langle\omega\rangle$ & $0.112$\\
energy-weighted mean, $M\omega_E$ & $0.151$\\
quanta over the lifetime, $N/(M_0/m_{\rm Pl})^2$ & $4.47$\\
$\bar c$; $\ \bar c/\alpha$ & $8.923\times10^{-7}$; $\ 0.011995$\\
$c_0/\alpha$, $c_1/\alpha$ & $0.012144$, $0.011998$\\
shares of $L=2,3,4,5$ & $62.5$, $17.5$, $7.5$, $3.9\,\%$\\
$K$ & $0.804$\\
\hline\hline
\end{tabular}
\end{center}
\end{table}

\section{All radiated species and the graviton channel}\label{sec:species}

A real black hole radiates every field that is light compared with its temperature, and also gravitons. The extension to these fields changes three ingredients, namely the angular wave functions, the statistics, and the greybody factors, but not the structure of the result.

\subsection{Fields of spin $s$}
A massless field of spin $s>0$ has two helicities, $h=\pm s$, and we write $g_s$ for the number of helicity states ($g_0=1$ for a real scalar, $g_s=2$ otherwise). The radiation field of helicity $h$ is expanded in spin-weighted harmonics ${}_hY_{jm}$ with $j\ge s$. The pair terms again integrate to zero over a long window, and they are also the only terms that pair opposite helicities, so $\Ecal_{LM}$ takes the form \eqref{eq:Eresult} with $\Gcal^{LM,h}_{jm,j'm'}=\oint Y^*_{LM}\,{}_hY^*_{jm}\,{}_hY_{j'm'}$. The angular sum generalizes to
\begin{equation}\label{eq:SLs}
S^{L,s}_{jj'}=\frac{(2j+1)(2j'+1)}{4\pi}\threej{L}{j}{j'}{0}{s}{-s}^2,
\end{equation}
independent of $M$ and of the sign of $h$ (Appendix~\ref{app:sphere}), and the $3j$ completeness relation $\sum_j(2j+1)\threej{L}{j}{j'}{0}{s}{-s}^2=1$ ensures that the shot-noise limit holds for every spin. For fermions Pauli blocking replaces Bose bunching, $n_b(1+n_a)\to n_b(1-n_a)$ in Eq.~\eqref{eq:wick}, and the occupation numbers are $n_j=\Gamma_{s,j}/(\ee^{\omega/\Thaw}+1)$. Repeating the steps above, a single field of spin $s$ gives $\langle\Delta C^2_\rms\rangle=K_s\ln(M_0/\Mend)\,\lPl^2$ with $K_s=64\pi\sum_L(2L+1)c^{(s)}_L/(\lambda_L\alpha_s)$. In the shot-noise limit
\begin{equation}\label{eq:KomegaE}
K_s\simeq\frac{16}{3}\,M\omega_E^{(s)},
\end{equation}
where $\omega_E$ is the ratio of the emission rates of $\sum\omega^2$ and $\sum\omega$ at fixed mass; $K_s$ is thus a direct measure of how hard the spectrum of spin $s$ is.

\subsection{The graviton channel}\label{sec:graviton}
The energy flux of gravitational radiation is $N_{AB}N^{AB}/32\pi$, so the term $\frac18N_{AB}N^{AB}$ in Eq.~\eqref{eq:constraint} is $4\pi$ times the graviton energy flux, on exactly the same footing as the matter term. Hawking gravitons are quantum fluctuations of $C_{AB}$ about the evaporating geometry, and they enter the memory through their energy flux: this is the nonlinear, Christodoulou memory of the Hawking gravitons \cite{christodoulou91,thorne92}. Within the constraint the electric memory is fixed by the radiated flux and the end points, so the Hawking gravitons enter only through their energy flux; their occupation is suppressed at low frequency, $\Gamma_{2,l}\propto(M\omega)^{2l+2}$, so they carry no soft flux of their own. We assume no independent incoming soft radiation, which the Hawking state does not fix. In the language of soft theorems the memory is the soft graviton that accompanies all the hard quanta, gravitons included \cite{sz16,strominger17}.

\subsection{Several species}
Different fields are independent in the Unruh state, so their variances add while together they set the mass loss. With $N_s(M)$ fields of spin $s$ lighter than $\Thaw$, Eq.~\eqref{eq:final} becomes
\begin{equation}\label{eq:Keff}
\big\langle\Delta C^2_\rms\big\rangle=\lPl^2\!\int_{\Mend}^{M_0}\!K_{\rm eff}(M)\frac{\dd M}{M},\quad K_{\rm eff}=\frac{\sum_sN_s\alpha_sK_s}{\sum_sN_s\alpha_s}.
\end{equation}
$K_{\rm eff}$ is the power-weighted average of the single-field coefficients, and therefore $\min_sK_s\le K_{\rm eff}\le\max_sK_s$ whatever the particle content.

\subsection{Greybody factors and coefficients}
For bosons the radial equation has the Regge--Wheeler form with potential $V_{s,l}=(1-2M/r)[l(l+1)/r^2+(1-s^2)2M/r^3]$; for $s=2$ the Zerilli potential gives the same transmission probabilities. For a massless spin-$\frac12$ field we use the supersymmetric partner potentials $V_\pm=W^2\pm\dd W/\dd r_*$ with $W=\kappa\sqrt{1-2M/r}/r$ and $\kappa=j+\frac12$, which share the same transmission probability. The numerical checks, including the low-frequency behaviour and the Weyl-fermion cross-section found by Unruh \cite{unruh76b}, are summarized in Appendix~\ref{app:numerics}. As a test of the rates, with two Weyl neutrinos, the photon and the graviton our coefficients give a total power of $2.01\times10^{-4}$, shared as $81.4\%$, $16.7\%$ and $1.9\%$, in agreement with Page \cite{page76}. The results are listed in Table~\ref{tab:spins}. Higher spins radiate harder quanta, and their memory coefficients grow accordingly, from $0.804$ for the scalar to $1.934$ for the graviton. Bose and Fermi corrections change $K_s$ by less than $4\times10^{-5}$, and the quadrupole carries $62.5\%$ in every case.

\begin{table}[t]
\caption{Single-field coefficients. $\alpha_s$ is per field, summed over helicities, in units of $\hbar c^6/G^2M^2$; $K_{s,\rm shot}=\frac{64\pi}{3}\bar c_s/\alpha_s$.}
\label{tab:spins}
\begin{center}
\begin{tabular}{lcccc}
\hline\hline
 & $s=0$ & $s=\frac12$ & $s=1$ & $s=2$\\
\hline
$g_s$ & 1 & 2 & 2 & 2\\
$\alpha_s$ ($10^{-5}$) & 7.439 & 8.183 & 3.364 & 0.3837\\
$\langle\omega\rangle/\Thaw$ & 2.81 & 4.23 & 5.71 & 8.69\\
$M\omega_E$ & 0.151 & 0.197 & 0.250 & 0.363\\
$K_s$ & 0.804 & 1.048 & 1.333 & 1.934\\
$10^5(K_s/K_{s,\rm shot}-1)$ & $+1.0$ & $-0.6$ & $+3.8$ & $+0.5$\\
\hline\hline
\end{tabular}
\end{center}
\end{table}

\subsection{Standard Model content}\label{sec:SM}
The Hawking temperature is $k_B\Thaw=1.06\times10^{13}\,{\rm GeV}\,(1\,{\rm g}/M)$. We use a step model in which a particle counts as massless when $k_B\Thaw$ exceeds its mass and is not emitted otherwise \cite{macgibbon90}, so the results of this subsection are model estimates. The content is the Standard Model and the graviton: the photon and the graviton at all temperatures; the lightest neutrino taken massless and the other two at the smallest masses allowed by oscillation data in the normal ordering, about $8.6$ and $50$\,meV; the charged leptons; three pions between $m_\pi$ and $\Lambda_{\rm QCD}=0.2$\,GeV, replaced above $\Lambda_{\rm QCD}$ by quarks and gluons; and $W^\pm$, $Z$ and the Higgs boson above their masses, the massive vectors contributing a massless vector and a real scalar each. Above the top mass the content is $4$ real scalars, $45$ Weyl fermions, $12$ vector fields and the graviton, with $K_{\rm eff}=1.059$. A massive stable particle reaches timelike rather than null infinity and contributes ordinary rather than null memory \cite{tolish14b}; for $E\gg m$ this approaches the null memory of the same energy, and decays and hadronization move energy through angles of order $m/E$, which are small only for $E\gg m$. Near each threshold the step model ignores both effects.

\begin{figure}[t]
\centering
\includegraphics[width=0.85\textwidth]{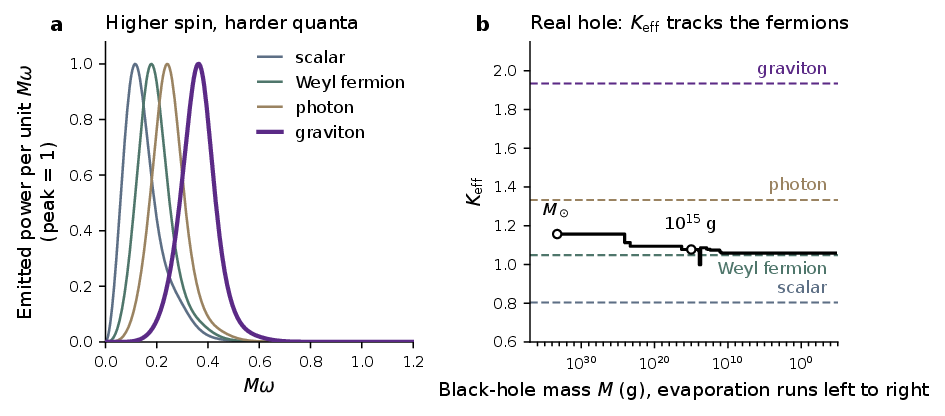}
\caption{(a) Power emitted per field per unit $M\omega$ for a real scalar, a Weyl fermion, the photon and the graviton, each scaled to its own peak; higher spins radiate harder quanta. (b) $K_{\rm eff}$ over the evaporation of a black hole with the Standard Model content, from $M_\odot$ to $m_{\rm Pl}$; dashed lines are the single-field values $K_s$, which bound $K_{\rm eff}$ for any content. The dip near $10^{14}$\,g is the short pion stage, and circles mark $M_\odot$ and $10^{15}$\,g.}
\label{fig:species}
\end{figure}

Integrating Eq.~\eqref{eq:Keff} with $\Mend=m_{\rm Pl}$, we find
\begin{align}\label{eq:SMresult}
M_0=M_\odot:&\quad\Delta C_\rms=9.8\,\lPl=1.6\times10^{-34}\,{\rm m},\nonumber\\
M_0=10^{15}\,{\rm g}:&\quad\Delta C_\rms=6.9\,\lPl=1.1\times10^{-34}\,{\rm m},
\end{align}
corresponding to averages of $K_{\rm eff}$ over $\ln M$ of $1.092$ and $1.062$. The rms memory is $17\%$ larger than in the scalar model, because the fermions and vectors that dominate the emission radiate harder quanta. For a solar-mass hole Weyl fermions supply $78\%$ of the mean square, vectors $18\%$, scalars $2.2\%$ and gravitons $2.1\%$. The gravitons' share of the memory exceeds their share of the power, since $K_2$ is the largest coefficient, and it is largest in the coldest stage, where only photons, gravitons and at most one neutrino are emitted: there they supply $5$ to $14\%$ of the memory variance. The evolution of $K_{\rm eff}$ is shown in Fig.~\ref{fig:species}. Within the step model the result is insensitive to the thresholds: rescaling all of them by a factor of $3$ changes $\Delta C_\rms$ by less than $0.1\%$, and giving all neutrinos masses near $50$\,meV raises it by $2.9\%$. More generally, within the massless model and with $\Mend=m_{\rm Pl}$, the bounds on $K_{\rm eff}$ imply, for any content of massless fields of spin $0$, $\frac12$, $1$ and $2$,
\begin{equation}\label{eq:anycontent}
8.4\,\lPl\le\Delta C_\rms(M_\odot)\le13.0\,\lPl .
\end{equation}

\section{Correlations among the Hawking quanta}\label{sec:corr}

So far the radiation has been treated as quasi-free: at each stage of the evaporation it is in the Unruh state of a hole at rest with the instantaneous mass, and the only correlations between quanta are those of that Gaussian state. The true state of the radiation carries further correlations, for two distinct reasons. The hole loses mass and recoils, so that energy, momentum and angular momentum conservation tie each quantum to the ones emitted before it. And if the evaporation is unitary, the final state is pure, and the correlations that purify it, those responsible for the Page curve \cite{page93,almheiri21}, connect early and late radiation. In this section we include both. The first kind can be computed explicitly; the second cannot be computed from first principles, but it can be bounded.

\subsection{Energy and angular momentum}
The total radiated energy is fixed, $E_{\rm rad}=M_0$, which is Eq.~\eqref{eq:L0}. In a rotation-invariant state $\Cov(\Ecal_{LM},E_{\rm rad})=0$ for $L\ge1$, since $E_{\rm rad}$ is a scalar while $\Ecal_{LM}$ carries angular momentum $L$. A vanishing covariance does not by itself imply that fixing $E_{\rm rad}$ leaves $\Var(\Ecal_{LM})$ unchanged: for a single quantum of random energy $e$, $\Ecal_{20}=eY_{20}(\bm n)$ is uncorrelated with $e$, yet its conditional variance $e^2/4\pi$ depends on $e$. Our evidence comes instead from the conserving emission model of Sec.~\ref{sec:recoilmodel}, in which energy is conserved exactly in every history and the memory multipoles reproduce the shot-noise variance (Table~\ref{tab:recoil}).

Angular momentum is less well controlled. Each quantum carries angular momentum of order $\hbar$, so the spin of the hole random-walks. For fields of spin $\frac12$, $1$ and $2$ a spinning hole sheds angular momentum faster than mass \cite{page76b}, and since about $9\,(M/m_{\rm Pl})^2$ quanta are emitted per e-fold of mass, a diffusion estimate gives a spin $J\sim\hbar M/m_{\rm Pl}$, i.e. $a_*\sim m_{\rm Pl}/M$; this is the relevant case for the Standard Model content, which is dominated by such fields. For nonchiral fields the emission pattern of a spinning hole is symmetric under reflection in its equatorial plane, so its quadrupole changes only at order $a_*^2$, which then matters only in the last e-fold. A hole that emits only scalars behaves differently: its deterministic spin evolution approaches $a_*\simeq0.555$ \cite{chambers97,taylor98}, and the stochastic spin of an initially Schwarzschild hole in the scalar model would require a separate calculation. Our recoil model tracks linear momentum but not spin, so for the scalar-only model the spin channel remains a limitation.

\subsection{Momentum and the recoil of the hole}\label{sec:recoilmodel}
Momentum conservation is more interesting. Let the hole have rest mass $M$ and four-velocity $u$, and let it emit a quantum of energy $\varepsilon$ in a direction $\bm n'$ that is isotropic in its rest frame. Exact conservation of four-momentum gives $M'^2=M^2-2M\varepsilon$ and a velocity kick $-\varepsilon\bm n'/(M-\varepsilon)$ in the previous rest frame. If $\bm P$ is the momentum of the hole in the frame of $\scri$, the emitted quantum has energy $k^0=\gamma\varepsilon(1+\bm v\cdot\bm n')$ in that frame. Averaging over $\bm n'$, we find the exact relation
\begin{equation}\label{eq:onestep}
\big\langle|\bm P'|^2\big\rangle=|\bm P|^2\Big(1-\frac{2\varepsilon}{M}+\frac{4\varepsilon^2}{3M^2}\Big)+\varepsilon^2 .
\end{equation}
In terms of $Q=|\bm P|^2/M^2=\gamma^2v^2$ this reads $\langle Q'\rangle=Q(1+4\varepsilon^2/3M'^2)+\varepsilon^2/M'^2$: it is the velocity of the hole, not its momentum, that performs a random walk. Each emission lowers $M^2$ by exactly $2x$, where $x=M\varepsilon$ is drawn from the same spectrum at every mass, so the quanta are spread uniformly in $M^2$. With $x_E=\langle x^2\rangle/\langle x\rangle=M\omega_E$, this gives
\begin{equation}\label{eq:recoil}
\big\langle|\bm P|^2\big\rangle=\frac{x_E}{2}\Big(1-\frac{M^2}{M_0^2}\Big)m_{\rm Pl}^2c^2,
\end{equation}
up to corrections of relative order $\varepsilon/M\sim0.1(m_{\rm Pl}/M)^2$; with Eq.~\eqref{eq:KomegaE}, $x_E=3K/16$. The momentum of the hole saturates at $(3K/32)^{1/2}m_{\rm Pl}c$, independently of $M_0$: $0.27\,m_{\rm Pl}c$ for the scalar and $0.32\,m_{\rm Pl}c$ with the Standard Model content. Its speed is $v\simeq0.3\,m_{\rm Pl}/M$; the formula would reach $v\sim1$ only at $M\sim0.3\,m_{\rm Pl}$, outside its domain of validity. With field content that changes along the evaporation, $x_E$ is replaced by its value at the current mass, and the leading solution is $M^2\int_M^{M_0}x_E(m)\,\dd m/m^3$.

This is quite different from the fixed-hole description, in which the radiated momentum fluctuates as $4\pi\Var_{\rm tot}(\Ecal_{1M})=x_E\ln(M_0/M)$, about $(3.6\,m_{\rm Pl}c)^2$ for a solar-mass hole. The difference is a genuine correlation among the quanta. Once the hole moves, emission that is isotropic in its rest frame carries on average the momentum $\varepsilon\bm v$, along $\bm v$ and hence against the net momentum of the quanta emitted earlier. A kick received at mass $M_j$ survives in the momentum of the hole only as the fraction $M/M_j$; the rest is returned to the radiation, which carries exactly zero momentum once the hole is gone, as Eq.~\eqref{eq:L1} demands. The mean anisotropy induced by this rocket effect is a pure dipole at first order in $v$; aberration changes the higher multipoles of individual realizations at first order, but their variance only at second order. At second order the squared energy of each quantum is multiplied on average by $1+\frac43|\bm P|^2/M^2$, and its pattern acquires a quadrupole, $\langle P_2(\cos\theta)\rangle\simeq\frac45v^2$ when weighted by energy and $\frac25v^2$ when weighted by number; both matter only in the last e-fold. The spread of the hole's position, of order $M_0^2$ in Planck units \cite{page80,flanagan21a}, does not change the memory at all, since a translation only shifts the retarded time at fixed angle and leaves the time-integrated energy per direction unchanged.

To test these statements and to measure the second-order effects, we simulated the evaporation as a sequence of single emissions with exact relativistic kinematics. Each quantum has $x=M\varepsilon$ drawn from the scalar Hawking spectrum and a direction isotropic in the rest frame of the hole; when the next emission would bring the rest mass below $m_{\rm Pl}$, the remaining four-momentum is released as a burst that is isotropic in the hole's frame. For each history we recorded the memory multipoles of the radiation and, with the same random numbers, those of a fixed hole. The results are summarized in Table~\ref{tab:recoil}. The momentum of the hole agrees with Eq.~\eqref{eq:recoil}, and the exact average of Eq.~\eqref{eq:onestep} over sampled spectra lies about $1\%$ above it at the end, as expected from the discreteness of the emissions; the radiated momentum vanishes to $10^{-14}$ in every history. For $L\ge2$ the recoiling and fixed holes differ by $\delta S_2\approx5.6\times10^{-3}$ in Planck units, independently of $M_0$. About half of this, $\frac{5}{12\pi}x_E^2=3.0\times10^{-3}$, is the Doppler boost of the squared energies of the last quanta, and the rest is the coherent Doppler quadrupole of the last quanta and of the final burst. Relative to the total, the change falls as $1/\ln(M_0/\Mend)$, to about $1.1\times10^{-3}$ for the quadrupole of a solar-mass hole ($1.4\times10^{-3}$ with the Standard Model content, scaling the end-point term with $x_E^2$); the octupole and $L=4$ shifts are of the same order. These numbers refer to this conserving model with its isotropic final burst. As shown in Sec.~\ref{sec:accum}, other end-point prescriptions with the same four-momentum can change $S_2$ by more, so energy--momentum conservation alone does not fix the end-point contribution.

\begin{table}[t]
\caption{Recoil Monte Carlo: $4000$ histories per initial mass, scalar spectrum, $\Mend=m_{\rm Pl}$, Planck units; errors in the last digits in parentheses. $S_L=\sum_M|\Ecal_{LM}|^2$ and $\delta S_L=S_L-S_L^{\rm fixed}$ for the same random numbers. $|\bm P|^2_{\rm fix}$ is the momentum the radiation would carry if the hole were held fixed.}
\label{tab:recoil}
\begin{center}
\begin{tabular}{rccccccc}
\hline\hline
$M_0$ & $\langle|\bm P|^2\rangle$ & Eq.~\eqref{eq:recoil} & $|\bm P|^2_{\rm fix}$ & $10^3\delta S_2$ & \multicolumn{3}{c}{$\delta S_L/S_L$ (\%)}\\
 & & & & & $L=2$ & $3$ & $4$\\
\hline
20 & 0.0757(10) & 0.0752 & 0.427 & 5.61(14) & 3.3 & 1.7(2) & 1.3(3)\\
40 & 0.0751(10) & 0.0753 & 0.525 & 5.72(16) & 2.7 & 0.7(2) & 1.1(2)\\
80 & 0.0765(10) & 0.0754 & 0.632 & 5.38(16) & 2.1 & 1.2(2) & 0.9(2)\\
160 & 0.0752(10) & 0.0754 & 0.751 & 5.69(17) & 2.0 & 0.8(2) & 0.8(2)\\
\hline\hline
\end{tabular}
\end{center}
\end{table}

\subsection{Correlations that purify the radiation}\label{sec:purify}
Whatever purifies the radiation, it can enter the variance of $\Ecal_{LM}=\sum_wQ_w$, a sum of window operators, only through the reduced states of single windows and of pairs of windows. Let $\sigma_w$ be the Unruh state of window $w$, $\rho_w$ and $\rho_{ww'}$ the reduced states of the exact radiation state, and define $\delta_1=\max_w\|\rho_w-\sigma_w\|_1$ and $\delta_2=\max_{w\ne w'}\|\rho_{ww'}-\rho_w\otimes\rho_{w'}\|_1$. For bounded operators on disjoint subsystems, with $q_w$ the norm of $Q_w$, elementary trace-norm inequalities give
\begin{equation}\label{eq:pairwise}
\Big|\Var_\rho(\Ecal_{LM})-\sum_w\Var_{\sigma_w}(Q_w)\Big|\le3\delta_1\sum_wq_w^2+\delta_2\Big(\sum_wq_w\Big)^2 .
\end{equation}
The energy multipoles are not bounded, so applying Eq.~\eqref{eq:pairwise} requires a restriction to an energy shell, and smooth overlapping windows require an explicit factorization into modes; with these caveats it is a heuristic estimate. With $\sum_wq_w\approx M_0\sqrt{(2L+1)/4\pi}$ it says that pairwise correlations could change the memory appreciably only if $\delta_2\gtrsim x_E\ln(M_0/\Mend)/[(2L+1)M_0^2]$, about $10^{-76}$ for a solar-mass hole.

How large are $\delta_1$ and $\delta_2$ in a pure state? For a state $|\psi\rangle$ drawn uniformly from a subspace of dimension $D$, with projector $\Pi$, the Haar moments give
\begin{equation}\label{eq:haar}
\mathbb E_\psi\big[\Var_\psi(A)\big]=\Var_C(A)-\frac{\Var_C(\Pi A\Pi)}{D+1},
\end{equation}
where $\Var_C$ is the variance in the mixed state $\Pi/D$. Since $\Var_C(\Pi A\Pi)\le\Var_C(A)$, the Haar average lies between $\frac{D}{D+1}\Var_C(A)$ and $\Var_C(A)$; that individual states stay close to this average requires a separate concentration estimate. We have checked Eq.~\eqref{eq:haar} by direct sampling (Appendix~\ref{app:numerics}).

Typicality brings a pure state close to the constrained mixed state $\Pi/D$, not to independent Unruh windows. For a full tensor-product space, a small subsystem of a typical pure state is nearly maximally mixed, $\mathbb E\,{\rm Tr}\rho_A^2=(d_A+d_B)/(D+1)$ \cite{lubkin78,page93b}, but in a constrained subspace the reduced states of $\Pi/D$ already carry the correlations imposed by the constraint \cite{goldstein06}. In the shell of $N$ qubits with $\sum_iZ_i=0$, for example, two sites have $\langle Z_iZ_j\rangle=-1/(N-1)$, so their correlation is only polynomially small although the dimension of the shell is exponential in $N$. For the radiation the analogous correlations are those imposed by energy, momentum and angular momentum conservation, which the two preceding subsections treat in a conserving emission model.

There is no tension between a Page curve and our result: in a typical state the correlations of order unity between early and late radiation are carried by operators that act on a large fraction of the radiation, whereas the memory is a sum of window operators. Turning this into a quantitative bound would require computing the memory variance in the full constrained ensemble, which we have not done. In the soft-hair picture \cite{hps16,hps17,pv21} the hard quanta are entangled with soft gravitons; the memory, the zero-frequency part of $C_{AB}$, is fixed by the hard flux through the constraint, so it inherits the statistics of the hard flux and adds no variance of its own. To summarize the status of the correlations: (i) Eq.~\eqref{eq:Keff} holds for the quasi-free Hawking state of independent fields; (ii) in the conserving recoil model the quadrupole memory of a solar-mass scalar hole changes by about $1.1\times10^{-3}$, with the end point fixed by an isotropic burst; (iii) Haar-typical states in a constrained subspace have the memory variance of the constrained mixed state up to a relative $1/(D+1)$; and (iv) the difference between that constrained ensemble and the quasi-free prediction, beyond the energy--momentum correlations of (ii), remains to be computed.

\section{Discussion}\label{sec:disc}

\subsection{Comparison with Flanagan's estimate}
Flanagan \cite{flanagan21a} models the evaporation as a sequence of emissions, each changing the electric shear potential $\Phi$, with $C^E_{AB}=(D_AD_B-\frac12\gamma_{AB}D^2)\Phi$ and hence $\Delta\Phi=2\Delta\Psi$, by a random field whose multipoles have variance $c_l^2$. Summed over the emissions this gives $\langle|\hat\varphi_{lm}|^2\rangle\approx c_l^2\ln(M_i/M)$, the same logarithm as Eq.~\eqref{eq:varlog}, with $c_l$ of order unity for $l$ of order unity and taken to fall exponentially at large $l$, as the transmission coefficients do. Our calculation fixes this coefficient. For the same scalar-flux observable,
\begin{equation}\label{eq:cFlanagan}
(c^{\rm F}_L)^2=\frac{(32\pi)^2c_L}{\alpha\lambda_L^2}\simeq\frac{121.2}{\lambda_L^2}
\end{equation}
for one scalar in units $G=\hbar=c=1$, which are the units of the charge formulas of Ref.~\cite{flanagan21a,flanagan17}; in the units $8\pi G=\hbar=c=1$ used for its evaporation model the coefficient is $4.82/\lambda_L^2$. The important difference is the angular dependence. The coefficient falls as $L^{-8}$, not exponentially. The transmission coefficients are indeed exponentially small in the partial wave $l$ of the field, but the memory is set by the multipoles $L$ of the radiated energy, which is quadratic in the field, and each quantum arrives in one direction. Sec.~\ref{sec:window} shows that this tail survives a smooth switching of the measurement.

Flanagan also finds a transient contribution on a cut $u=u_0$ during the evaporation, from quanta that have been only partly received and whose arrival times are shifted by the displacement of the hole, $\dd\Phi^2_{\rm tr}/\dd\ln l\sim M_i^2/(l^9M^3)$ up to $l_{\rm crit}\sim M_i^2/M$ \cite{flanagan21a}. That effect concerns the shear on cuts during the evaporation, where the mass aspect and the displacement history also enter; after the evaporation every quantum has been received and the hole is gone, so only Eq.~\eqref{eq:keyrelation} remains. Two further points concern the hole itself. In the simple stochastic model of Ref.~\cite{flanagan21a} the momentum of the hole grows as $[\ln(M_i/M)]^{1/2}$. The full BMS model of that reference contains the corresponding boost drift, the term $v_n\Delta E_n$ in its Eq.~(3.27b), but drops it in the slow-motion limit, Eqs.~(3.28b) and (3.30b), because it is suppressed by $1/M$ per step. Since this term is systematic while the kicks are random, it accumulates over the many steps of an e-fold, and keeping it makes the momentum saturate as in Eq.~\eqref{eq:recoil}. And the large late-time fluctuations of the mass at a fixed time found there concern the timing of the evaporation; the memory depends only on the sequence of emitted energies, through $\sum\varepsilon^2$, and is insensitive to them.

\subsection{Supertranslated vacua and soft hair}
The physical content of our result is best phrased in terms of the vacuum structure of gravity. Before the collapse and after the evaporation the spacetime near $\scri$ is in a vacuum, and the two vacua differ by the supertranslation $\Delta\Psi$. Since the constraint holds as an operator identity, $\Delta\Psi_{LM}$ is a function of the hard radiation, and the final supertranslation labels are correlated with the directions and energies of the emitted quanta. If the joint state of the hard and soft radiation is pure, as unitarity requires, these correlations make it an entangled superposition of supertranslated vacua; in the semiclassical Hawking description they appear as classical correlations in a mixture. The covariance computed here is the same in both cases and does not distinguish them. This is the kind of hard--soft correlation invoked in discussions of soft hair \cite{hps16,hps17,pv21}, here computed quantitatively: the soft labels have the covariance \eqref{eq:spectrum}. Supertranslation hair implanted before the evaporation, by contrast, drops out of the memory (Sec.~\ref{sec:mean}), consistently with the invariance of the Hawking spectrum under matter-induced supertranslations \cite{compere19}. A natural next step is to relate this asymptotic soft sector to the horizon supertranslation Goldstone modes of an evaporating black hole \cite{donnay16,maitra20,ghosh26}, whose coupling to the scalar field is through the energy flux across the horizon. The fluctuating memory computed here provides the gauge-invariant baseline for such a comparison, namely the part of the soft sector fixed by the hard flux alone.

\subsection{Size and limitations}
The effect is tiny: the strain at a distance $r$ is $\Delta C_\rms/r\approx1.6\times10^{-34}\,{\rm m}/r$, about $10^{-45}$ at one astronomical unit, so the interest of the result is conceptual rather than observational. Our calculation rests on several approximations. The evaporation is treated adiabatically and semiclassically, which is controlled only for $\Mend\gg m_{\rm Pl}$; within the semiclassical description the last one or two e-folds change the result by about $1\%$ for a solar-mass hole, but the Planck-scale end point, whose final decay energy--momentum conservation does not fix, can change the mean-square memory by about $5\%$ ($10\%$ for $10^{15}$\,g). We work at first order in Newton's constant and drop the news of the memory itself; the magnetic memory vanishes for the stationary end states considered here (Sec.~\ref{sec:setup}). The Standard Model content is described by a step model, which ignores massive particles near threshold, their ordinary memory and fields of spin $\frac32$. The spin of a hole that emits only scalars is not tracked. Finally, the correlations that purify the radiation have been related to the constrained ensemble but not computed.

\section{Conclusions}\label{sec:concl}

In this paper, we have computed the gravitational memory that Hawking radiation leaves at null infinity after the complete evaporation of a Schwarzschild black hole. The supermomentum constraint relates the electric memory potential, multipole by multipole, to the angular distribution of the radiated energy. Since the hole radiates isotropically on average, the mean memory vanishes, and it continues to vanish for a moving hole and for a hole that carries supertranslation hair. The memory itself, however, is not zero. Every Hawking quantum reaches the celestial sphere at a single point, so the radiated energy carries an angular shot noise with the same variance in every multipole, and the constraint turns this noise into a random supertranslation of the final vacuum. The memory is an approximately Gaussian random field with angular spectrum $\propto\lambda_L^{-2}\ln(M_0/\Mend)$, and its sky-averaged mean square is $\ell_{\rm Pl}^2\int K_{\rm eff}\,\dd\ln M$, where $K_{\rm eff}$ measures the hardness of the Hawking spectrum. Numerically, $K=0.804$, $1.048$, $1.333$ and $1.934$ for spins $0$, $\frac12$, $1$ and $2$, the quadrupole carries $62.5\%$, and a solar-mass hole with the Standard Model content, in a step model, leaves an rms memory of about $9.8$ Planck lengths, of which gravitons, through their nonlinear memory, supply about $2\%$ of the mean square.

We have also examined the robustness of the result. The angular shot noise is not an artefact of an idealized measurement: for a smoothly switched window the shot-noise correction falls as $(\Thaw T)^{-4}$, and the much smaller Bose term changes at order $(M/T)^2$. In a conserving recoil model, momentum conservation acts through the recoil of the hole, whose momentum saturates at about $0.3$ Planck momenta instead of growing with the initial mass, and the quadrupole memory changes by only about $10^{-3}$. Typical pure states reproduce the memory variance of the ensemble constrained by the conservation laws, while the remaining difference between that ensemble and the quasi-free Hawking state, and the Planck-scale end point, which can change the mean square by several per cent, are the main open points. Compared with earlier estimates, our analysis fixes the coefficient of the logarithmic growth and replaces the assumed exponential falloff at high multipole order by a power law.

These results show that black hole evaporation leaves behind supertranslation labels correlated with the emitted radiation; in a unitary evaporation these correlations amount to an entangled superposition of supertranslated vacua. It would be interesting to extend the analysis to rotating black holes, where the mean memory need not vanish, and to connect the asymptotic soft sector computed here with the dynamics of horizon supertranslation Goldstone modes during the evaporation.

\section*{Acknowledgments}
The author acknowledges financial support from the Ministry of Education, Government of India, through a research fellowship at the Indian Institute of Technology Guwahati. The author used an AI assistant, for help with numerical code, cross-checks and drafting of the manuscript.

\appendix

\section{Identities on the sphere}\label{app:sphere}

\emph{Double divergence.} On the unit sphere $R_{AB}=\gamma_{AB}$, so the Ricci identity gives $D^BD_AD_B\Psi=D_AD^2\Psi+D_A\Psi$ and hence $D^AD^BD_AD_B\Psi=D^2D^2\Psi+D^2\Psi$. Since $D^AD^B(\gamma_{AB}D^2\Psi)=D^2D^2\Psi$, we obtain Eq.~\eqref{eq:DD}. On a spherical harmonic $D^2(D^2+2)Y_{LM}=L(L+1)[L(L+1)-2]Y_{LM}=\lambda_LY_{LM}$. The magnetic term in Eq.~\eqref{eq:EB} reduces under $D^AD^B$ to $\epsilon^{AB}D_AD_B(\cdots)=0$.

\emph{Norm of the electric harmonics.} $X^{(LM)}_{AB}=(2D_AD_B-\gamma_{AB}D^2)Y_{LM}$ is traceless, so only $2D^AD^BY^*_{L'M'}$ survives in the contraction with its conjugate; integrating by parts twice and using Eq.~\eqref{eq:DD},
$\oint X^{(LM)}_{AB}X^{(L'M')AB*}=2\lambda_L\delta_{LL'}\delta_{MM'}$.

\emph{Gaunt sums.} The integral of three spin-weighted harmonics with $s_1+s_2+s_3=0$ is
\begin{align}
&\oint{}_{s_1}Y_{j_1m_1}{}_{s_2}Y_{j_2m_2}{}_{s_3}Y_{j_3m_3}\,\dd\Omega=\nonumber\\
&\sqrt{\tfrac{(2j_1+1)(2j_2+1)(2j_3+1)}{4\pi}}\threej{j_1}{j_2}{j_3}{m_1}{m_2}{m_3}\threej{j_1}{j_2}{j_3}{-s_1}{-s_2}{-s_3}.
\end{align}
With ${}_hY^*_{jm}=(-1)^{h+m}{}_{-h}Y_{j,-m}$, the three harmonics in $\Gcal^{LM,h}$ have spin weights $0$, $-h$ and $h$. The orthogonality relation $\sum_{m,m'}\threej{L}{j}{j'}{-M}{-m}{m'}^2=1/(2L+1)$ then gives Eq.~\eqref{eq:SLs}, independent of $M$; reversing the signs of the lower entries multiplies a $3j$ symbol by $(-1)^{L+j+j'}$, so the result depends only on $s=|h|$. For $s=0$ it reduces to Eq.~\eqref{eq:SL}. These identities, and the telescoping sum \eqref{eq:telescope}, were also checked symbolically and by quadrature.

\section{Numerical details and checks}\label{app:numerics}

{\bf\emph{Greybody factors:}} We integrate the radial equation from $r_*=-80M$ (scalar) or $-200M$ (other spins), where the potential is negligible and the solution is purely ingoing at the horizon, using an eighth-order Runge--Kutta method with relative tolerance $10^{-10}$, and decompose the solution into WKB waves at $r_{\max}=\max(400M,400/\omega)$. Flux conservation $\Gamma+R=1$ holds to $10^{-9}$ on all grids. A four times larger $r_{\max}$ and a tighter tolerance change $\Gamma$ by less than $3\times10^{-7}$. At low frequency $\Gamma_0\to16M^2\omega^2$, the scalar absorption cross-section equals the horizon area, and the computed $\Gamma$ scale as $(M\omega)^{2l+2}$ for bosons and $(M\omega)^{2j+1}$ for fermions; for the Weyl fermion the low-frequency cross-section per helicity is $2\pi M^2$, one eighth of the scalar's, as found by Unruh \cite{unruh76b}. At $M\omega=1.2$ the absorption cross-sections lie within a few per cent of the geometric-optics value $27\pi M^2$. For spin $\frac12$ the partner potentials $V_\pm$ give the same transmission probabilities to $2\times10^{-7}$.

{\bf\emph{Finite windows:}} For $w_T$ the Parseval identities $\int_0^\infty g\,\dd s=35\pi/128$ and $\int_0^\infty s^2g\,\dd s=5\pi^3/8$, with $|\tilde w_T(\nu)|^2=T^2g(\nu T)$, and the identity \eqref{eq:Iw} against a direct evaluation of $I_w$ hold to $10^{-6}$. The switching correction lies below the bound \eqref{eq:switchbound} for all windows computed, down to $T=10M$.

{\bf\emph{Recoil model and typicality:}} In the Monte Carlo of Sec.~\ref{sec:recoilmodel} energy and momentum are conserved to $10^{-14}$ in every history, and the burst pattern has $\langle P_2\rangle/v^2=0.8000$ for $v\to0$. Iterating the exact average \eqref{eq:onestep} over $4\times10^4$ sampled spectra gives $\langle|\bm P|^2\rangle=0.0758$ and $0.0761$ at the end for $M_0=20$ and $40$, which the Monte Carlo reproduces within its errors. In the coefficients $c_L$ the shot term is summed analytically by completeness and the Bose term with explicit $3j$ symbols, so no truncation of the unoccupied partner waves enters. Equation~\eqref{eq:haar} was checked by sampling $10^5$ random states in subspaces of dimension $6$, $24$ and $48$ of a $48$-dimensional space, and for random pure states of $4$, $8$ and $12$ qubits with $A=\sum_ia_iZ_i$; sampled and predicted values agree within the statistical errors, at the $10^{-3}$ level.


\end{document}